\documentclass[aps,prd,reprint,floatfix,longbibliography,superscriptaddress,nofootinbib,amsmath,amssymb]{revtex4-2}
\usepackage[T1]{fontenc}
\usepackage{graphicx,xcolor}
\usepackage{microtype,slashed}
\usepackage[colorlinks=true,linkcolor=blue!50!black,citecolor=blue!50!black,urlcolor=blue!50!black]{hyperref}
\graphicspath{{figures/}{./}}
\newcommand{\dd}{\mathrm{d}}
\newcommand{\aem}{\alpha_{\mathrm{em}}}
\newcommand{\GeV}{\,\mathrm{GeV}}

\begin{document}
\title{Soft-photon recoil and Coulomb corrections in lepton-pair production in ultraperipheral heavy-ion collisions}
\author{Xinbai Li}
\author{Zebo Tang}
\author{Xin Wu}
\author{Wangmei Zha}
\email[Corresponding author: ]{first@ustc.edu.cn}
\affiliation{University of Science and Technology of China, Hefei 230026, China}
\date{December 8, 2026}
\begin{abstract}
In ultraperipheral heavy-ion collisions, dilepton azimuthal asymmetries are dominated by initial-photon linear polarization at low pair transverse momentum and by final-state soft-photon recoil well above the coherent scale $1/R_A$. Photon-energy loss also reduces the single-track acceptance. However, the Sudakov convolutions used here fix the pre-radiation pair mass and rapidity, missing this loss; their two-dimensional form can violate the bound $|A_n|\le2$. We incorporate final-state radiation (FSR) via the universal massive soft-photon current and higher-order (HO) screened Coulomb corrections into multidimensional Monte Carlo integration for LHC Pb+Pb muon-pair and RHIC Au+Au electron--positron production. Experimental selections are applied to the reconstructed post-radiation lepton four-momenta. In the ATLAS $0n0n$ acoplanarity tail ($0.004<\alpha<0.020$), Coulomb corrections suppress the cross section by $11\%$--$19\%$, and the FSR calculation describes the data better than the Sudakov prediction, which overestimates the measurement. Photon energy loss lowers lepton momenta and reduces fiducial cross sections across mass-resolved rapidity spectra. For RHIC electron--positron pairs, photon recoil flips $A_2$ from negative to positive. In the radiation-dominated region, the azimuthal harmonics $A_2$ and $A_4$ from the FSR calculation remain substantially smaller than the Sudakov predictions and closer in magnitude to the STAR preliminary results. This framework disentangles production-stage strong-field Coulomb suppression from angular correlations induced by radiative recoil and establishes a QED baseline for heavy-ion dilepton production.
\end{abstract}
\maketitle

\section{Introduction}\label{sec:intro}
Relativistic heavy nuclei moving at nearly the speed of light carry extreme, Lorentz-contracted electromagnetic (EM) fields that drive quantum electrodynamics (QED) into an intense strong-field regime~\cite{Bertulani:2005ru,Baltz:2007kq,Klein:2020fmr,Brandenburg:2022tna}.
For a nucleus of charge $Z$ and Lorentz factor $\gamma$, the peak electric field strength at collision impact parameter $b$ scales as $eE_{\max}\simeq Z\aem\gamma/b^2$.
At $b\simeq15$ fm, this field reaches approximately $5\times10^{20}\,\mathrm{V/cm}$ in Au+Au collisions at $\sqrt{s_{\mathrm{NN}}}=200$ GeV at the Relativistic Heavy Ion Collider (RHIC) and $10^{22}\,\mathrm{V/cm}$ in Pb+Pb collisions at $5.02$ TeV at the Large Hadron Collider (LHC).
Both values far exceed the Schwinger critical electric field, $E_{\mathrm{cr}}\simeq1.3\times10^{16}\,\mathrm{V/cm}$~\cite{Baur:2008StrongFields}.
In the equivalent photon approximation (EPA), these Lorentz-contracted EM fields of the colliding nuclei act as fluxes of quasireal photons~\cite{Budnev:1975,Vidovic:1993PhotonFlux,Bertulani:2005ru,Klein:2016yzr}.
Vacuum lepton-pair production then proceeds at lowest order through the Breit--Wheeler fusion of two photons---one from each nucleus---via $\gamma\gamma\to\ell^+\ell^-$~\cite{Breit:1934,Klein:2020jom,Wang:2021kxm}.

Beyond this lowest-order baseline, two distinct higher-order QED mechanisms reshape heavy-ion dilepton production: final-state photon radiation from the leptons and multiphoton Coulomb exchanges with the nuclei. Final-state radiation modifies the outgoing lepton momenta and angular distributions, with single-photon emission providing the leading real-emission contribution~\cite{Shao:2024dmk}. For nearly back-to-back pairs, this emission is dominated by soft photons radiated predominantly along the lepton directions~\cite{Klein:2020jom,Shao:2022stc,Shao:2023zge}. Recoil from these collinear soft photons directly broadens the pair transverse-momentum spectrum and induces azimuthal correlations between the pair momentum and the lepton axis~\cite{Shao:2022stc,Shao:2023zge}. At the same time, additional photon exchanges between the leptons and the colliding nuclei generate Coulomb corrections~\cite{Ivanov:1999Coulomb,Baltz:2001Coulomb}. For gold and lead, $Z\aem\simeq0.6$ approaches unity, placing these multiphoton couplings in a nonperturbative strong-field QED regime.

Experimentally, these radiative and strong-field QED effects are isolated in ultraperipheral collisions (UPCs), where the impact parameter $b$ exceeds the sum of the nuclear radii and hadronic interactions are absent~\cite{Bertulani:2005ru,Klein:2020fmr,STAR:2004bzo,PHENIX:2009xtn,ALICE:2013wjo,STAR:2023vvb}.
In this clean exclusive setting, RHIC and LHC experiments have mapped differential cross sections in pair mass, rapidity, transverse momentum, and acoplanarity~\cite{STAR:2004bzo,PHENIX:2009xtn,ALICE:2013wjo,STAR:2019wlg,ATLAS:2020epq,CMS:2020skx,ATLAS:2022srr,STAR:2023vvb}.
At low pair transverse momentum, the linear polarization of the incoming photons produces azimuthal modulations in the lepton-pair cross section~\cite{Li:2019yzy,Li:2019sin,Shi:2024gex}.
STAR first observed this signature by extracting the $\cos2\phi$ and $\cos4\phi$ harmonics of electron--positron pairs~\cite{STAR:2019wlg}.
Tagging forward neutrons from nuclear Coulomb dissociation further provides an experimental handle on the impact parameter, resolving pair production across distinct nuclear separations~\cite{Baltz:2009Breakup,Brandenburg:2020ozx,CMS:2020skx}.
Beyond testing QED in vacuum, calculations calibrated against these UPC measurements provide the indispensable baseline for hadronic heavy-ion collisions, separating coherent photon-induced backgrounds from nuclear-matter electromagnetic effects and residual magnetic fields~\cite{STAR:2018ldd,ATLAS:2018pfw,ALICE:2022hvk,ATLAS:2022yad,Klein:2018fmp,Zha:2018tlq,Klein:2020jom,Wang:2022gkd}.

Extending these UPC benchmarks well above the coherent scale ($q_T \sim 1/R_A$), recent STAR measurements in Au+Au and U+U UPCs probe azimuthal asymmetries where final-state soft-photon recoil overtakes initial-field polarization~\cite{Jindal:2025InitialStages,Shao:2023zge}. In this recoil-dominated region, however, the Sudakov calculation shown with the data predicts second- and fourth-order harmonics ($A_2$ and $A_4$) substantially larger than the measured values~\cite{Shao:2023zge,Tamis:2025STAROverview}. This discrepancy points to two potential limitations of the Sudakov comparison used here. Holding the pre-radiation pair mass and rapidity $(W, Y)$ fixed ignores the photon-energy loss that drives individual leptons below the single-track $p_T$ threshold and reduces the fiducial acceptance. With the QED production input used here, the two-dimensional Sudakov convolution can also violate the bound $|A_n|\le 2$ on the azimuthal harmonics. Addressing this regime requires incorporating real-photon recoil for massive leptons with four-momentum conservation and applying the experimental track selection directly to the lepton four-momenta reconstructed after photon emission~\cite{Zha:2021jhf,ATLAS:2020epq}.

In this work, we incorporate the universal soft-photon current for massive leptons~\cite{Low:1958Soft,Dittmaier:1999mb} into a multidimensional Monte Carlo calculation of QED lepton-pair production with higher-order screened Coulomb corrections~\cite{Zha:2021jhf,Li:2023CoulombDifferential}. We apply the experimental track selection directly to the on-shell lepton four-momenta reconstructed after photon emission. Comparing the LO, HO, LO+FSR, and HO+FSR calculations against LO+Sudakov (labeled Sudakov in the figures) disentangles multiphoton Coulomb corrections from final-state radiative recoil. At the LHC, the FSR calculation describes the ATLAS muon-pair acoplanarity tail near $\alpha\sim10^{-2}$ better than the Sudakov prediction and captures the radiative suppression of the mass-resolved fiducial rapidity spectra. For electron--positron pairs at RHIC, incorporating soft-photon recoil for massive leptons and post-radiation track selection yields radiative $A_2$ and $A_4$ amplitudes that remain well within $|A_n|\le 2$ and lie substantially below the Sudakov predictions in the radiation-dominated region. Post-radiation recoil kinematics and lepton acceptance thus jointly govern both the fiducial yields and the angular modulations.

Section~\ref{sec:theory} presents lepton-pair production with screened Coulomb corrections, soft-photon radiation and recoil reconstruction, and the Sudakov comparison. Section~\ref{sec:results} presents quantitative comparisons across LHC and RHIC kinematics, followed by a summary of our conclusions. The appendices detail the pair-rest-frame axis conventions, infrared cancellation and radiative normalization, and the analytic derivation of the bound on the azimuthal harmonics in the Sudakov comparison.

\section{Theoretical framework}\label{sec:theory}
The two-photon process for lepton-pair production can be written as
\begin{equation*}
 \gamma(k_1)+\gamma(k_2)\to\ell^+(\bar p_+)+\ell^-(\bar p_-).
\end{equation*}
The produced lepton pair carries total four-momentum $Q=k_1+k_2=\bar p_++\bar p_-$, invariant mass $W=\sqrt{Q^2}$, transverse momentum $\boldsymbol Q_T=\boldsymbol k_{1T}+\boldsymbol k_{2T}$, and rapidity $Y=\tfrac12\ln[(Q^0+Q^z)/(Q^0-Q^z)]$. In the pair rest frame, the lepton four-momenta are denoted by $\bar p_\pm^{(Q)}$, and the unit vector $\hat{\boldsymbol n}$ points along the three-momentum $\bar{\boldsymbol p}_+^{(Q)}$.

\subsection{Lepton-pair production and Coulomb corrections}
In the straight-line approximation, the nuclei follow trajectories with constant four-velocities $u_{1,2}$ and transverse separation $b^\mu=(0,\boldsymbol b,0)$~\cite{Zha:2021jhf,Li:2023CoulombDifferential}. Their Lorentz-contracted electromagnetic fields are given in momentum space by the external four-potentials
\begin{equation}
 A_{1,2}^{\mu}(k)=-2\pi Ze\,u_{1,2}^{\mu}\delta(k\cdot u_{1,2})
 \frac{f(k^2)}{k^2}e^{\pm ik\cdot b/2}.
 \label{eq:externalfield}
\end{equation}
Here $k$ is the four-momentum transferred from the nucleus and $Z$ is the nuclear charge number. The form factor $f(k^2)$ is the normalized Fourier transform of the nuclear charge density. The calculation uses the analytic parametrization~\cite{Klein:2016yzr}
\begin{equation}
 f(k^2)=
 \frac{3[\sin(\kappa R_A)-\kappa R_A\cos(\kappa R_A)]}
 {(\kappa R_A)^3(1+a_0^2\kappa^2)} ,
 \label{eq:chargeformfactor}
\end{equation}
where $\kappa=\sqrt{-k^2}$, $a_0=0.70$ fm, and $R_A=1.16A^{1/3}(1-1.16A^{-2/3})$ fm, with $A$ the nuclear mass number.

At lowest order, one photon from each nucleus enters the production amplitude,
\begin{equation}
 \mathcal M_{\mathrm{LO}}=-ie^2\int\frac{\dd^4 k_1}{(2\pi)^4}
 A_1^\mu(k_1)A_2^\nu(k_2)
 \bar u(\bar p_-)\mathcal T_{\mu\nu}v(\bar p_+).
 \label{eq:productionamplitude}
\end{equation}
The Dirac tensor contains the direct and crossed contributions and is given by
\begin{align}
 \mathcal T_{\mu\nu}={}&
 \gamma_\mu\frac{\slashed{\bar p}_--\slashed{k}_1+m_\ell}
 {(\bar p_--k_1)^2-m_\ell^2+i0}\gamma_\nu\nonumber\\
 &+\gamma_\nu\frac{\slashed{\bar p}_--\slashed{k}_2+m_\ell}
 {(\bar p_--k_2)^2-m_\ell^2+i0}\gamma_\mu ,
 \label{eq:productiontensor}
\end{align}
where $m_\ell$ is the lepton mass. In the nuclear center-of-mass frame, the colliding nuclei move with four-velocities $u_{1,2}=\gamma(1,0,0,\pm\beta)$, where $\beta$ is the nuclear speed. The delta functions in Eq.~\eqref{eq:externalfield} fix the longitudinal photon kinematics to $k_{1,2}^0=(Q^0\pm\beta Q^z)/2$ and $k_{1,2}^z=\pm k_{1,2}^0/\beta$. Integrating out these longitudinal components reduces the amplitude to a two-dimensional convolution over $\boldsymbol k_{1T}$, with $\boldsymbol k_{2T}=\boldsymbol Q_T-\boldsymbol k_{1T}$ and photon virtualities $k_i^2=-\boldsymbol k_{iT}^2-(k_i^0/(\gamma\beta))^2$. Factoring out the lepton spinors via $\mathcal M_{\mathrm{LO}}=\bar u(\bar p_-)\widehat{\mathcal M}_{\mathrm{LO}}v(\bar p_+)$, defining $w_i=u_i/\gamma$, and omitting an overall phase factor that cancels in the cross section, we obtain
\begin{align}
 \widehat{\mathcal M}_{\mathrm{LO}}
 &=-ie^2\int\frac{\dd^4 k_1}{(2\pi)^4}
 A_1^\mu(k_1)A_2^\nu(k_2)\mathcal T_{\mu\nu}\nonumber\\
 &=-\frac{i}{2\beta}\left(\frac{Ze^2}{2\pi}\right)^2
 \int\dd^2\boldsymbol k_{1T}\,e^{i\boldsymbol k_{1T}\cdot\boldsymbol b}
 \nonumber\\
 &\quad\times
 \frac{f(k_1^2)f(k_2^2)}{k_1^2k_2^2}\,
 w_1^\mu w_2^\nu\mathcal T_{\mu\nu}.
 \label{eq:reducedamplitude}
\end{align}
Summing the squared lowest-order amplitude in Eq.~\eqref{eq:reducedamplitude} over the lepton spins gives~\cite{Zha:2021jhf,Li:2023CoulombDifferential}
\begin{align}
 \mathcal P_{\mathrm{LO}}(\bar p_+,\bar p_-,\boldsymbol b)
 &=\sum_{s_+,s_-}|\mathcal M_{\mathrm{LO}}(\bar p_+,\bar p_-,\boldsymbol b)|^2\nonumber\\
 &=\frac{4(Z\aem)^4}{\beta^2}
 \int\dd^2\boldsymbol k_{1T}\,\dd^2\boldsymbol k'_{1T}\,
 e^{i\boldsymbol\Delta_T\cdot\boldsymbol b}
 \nonumber\\
 &\quad\times\mathcal L(\boldsymbol k_{1T},\boldsymbol k'_{1T})
 \prod_{a=1}^2\frac{f(k_a^2)f(k_a'^2)}{k_a^2k_a'^2},
 \label{eq:productionprobability}
\end{align}
where $\boldsymbol\Delta_T=\boldsymbol k_{1T}-\boldsymbol k'_{1T}$ and the spin trace is
\begin{equation}
 \mathcal L=\operatorname{Tr}\!\left[
 (\slashed{\bar p}_-+m_\ell)\mathcal D
 (\slashed{\bar p}_+-m_\ell)\overline{\mathcal D}\right].
 \label{eq:spintrace}
\end{equation}
Here, $\mathcal D=w_1^\mu w_2^\nu\mathcal T_{\mu\nu}(k_1,k_2)$ denotes the contracted Dirac matrix of the amplitude, while the primed photon momenta belong to the complex-conjugate amplitude and satisfy $k_1'+k_2'=Q$. The corresponding conjugate matrix is $\overline{\mathcal D}=\gamma^0\mathcal D^\dagger(\boldsymbol k'_{1T})\gamma^0$, which takes the explicit form
\begin{equation}
\begin{aligned}
 \overline{\mathcal D}
 &=\slashed w_2
 \frac{\slashed{\bar p}_--\slashed k'_1+m_\ell}
 {(\bar p_--k'_1)^2-m_\ell^2-i0}\slashed w_1\\
 &\quad+\slashed w_1
 \frac{\slashed{\bar p}_--\slashed k'_2+m_\ell}
 {(\bar p_--k'_2)^2-m_\ell^2-i0}\slashed w_2 .
\end{aligned}
 \label{eq:conjugatematrix}
\end{equation}
The amplitude and its complex conjugate share identical longitudinal photon momenta, whereas their transverse momenta $\boldsymbol k_{1T}$ and $\boldsymbol k'_{1T}$ are integrated independently. The phase factor $e^{i(\boldsymbol k_{1T}-\boldsymbol k'_{1T})\cdot\boldsymbol b}$ gives the dependence on the nuclear impact parameter.

At a given nuclear impact parameter, gold and lead nuclei generate strong electromagnetic fields with $Z\alpha_{\mathrm{em}}\sim 0.6$, where multiphoton Coulomb exchanges cannot be neglected. These higher-order exchanges are incorporated through the eikonal phase of a screened nuclear Coulomb potential~\cite{Zha:2021jhf,Li:2023CoulombDifferential}. In the ultrarelativistic limit ($\beta\to 1$), the screening scale $\lambda=\omega/\gamma$ for an exchanged photon of energy $\omega$ regularizes the long-range transverse Coulomb phase. In terms of the transverse radius $\rho$ and beam coordinate $z$, the screened potential and its transverse phase are
\begin{align}
 V(\rho,z)&=-\frac{Z\aem}{\sqrt{\rho^2+z^2}}
 e^{-\lambda\sqrt{\rho^2+z^2}},\\
 \chi(\rho)&=\int_{-\infty}^{\infty}\dd z\,V(\rho,z)
 =-2Z\aem K_0(\lambda\rho).
 \label{eq:coulombphase}
\end{align}
The Coulomb-corrected photon factor is obtained by Fourier transforming the screened eikonal factor,
\begin{equation}
 G_{\mathrm{HO}}(k_T,\omega)
 =\frac{1}{2i}\int_0^\infty\dd\rho\,\rho J_0(k_T\rho)
 \big[e^{-i\chi(\rho)}-1\big].
 \label{eq:coulombpropagator}
\end{equation}
Expanding the eikonal factor $e^{-i\chi}$ to first order in $Z\aem$ recovers $G_{\mathrm{LO}}=Z\aem/(k_T^2+\lambda^2)$, the lowest-order photon propagator factor for each nucleus in the ultrarelativistic limit ($\beta\to 1$).
Here $k_T=|\boldsymbol k_T|$, and $J_0$ and $K_0$ are the Bessel function of the first kind and the modified Bessel function of the second kind, respectively.
The higher-order production probability $\mathcal P_{\mathrm{HO}}$ is then evaluated by replacing each lowest-order scalar propagator factor $Z\aem/(-k_a^2)$ with $G_{\mathrm{HO}}(k_{aT},\omega_a)$ (and $G_{\mathrm{HO}}^*(k'_{aT},\omega_a)$ in the conjugate amplitude), while retaining the nuclear charge form factors $f(k_a^2)f(k_a'^2)$.

The production cross section for $X=\mathrm{LO}$ or $\mathrm{HO}$, with neutron selection $C$, is given by
\begin{align}
 \dd\sigma^{\mathrm{prod}}_{X,C}
 &=\dd^2\boldsymbol b\,P_{\mathrm{nohad}}(b)P_C(b)
 \mathcal P_X(\bar p_+,\bar p_-,\boldsymbol b)\,\dd\Phi_2,\\
 \dd\Phi_2&=\frac{\dd^3\bar p_+}{(2\pi)^3\,2\bar E_+}
 \frac{\dd^3\bar p_-}{(2\pi)^3\,2\bar E_-}.
 \label{eq:productionphase}
\end{align}
$P_{\mathrm{nohad}}(b)$ is the probability that no hadronic interaction occurs, calculated in the optical Glauber model from the nuclear thickness functions and the nucleon--nucleon interaction cross section~\cite{Brandenburg:2020ozx,Zha:2021jhf}.

Within these hadronically quiet collisions, the factor $P_C(b)$ specifies the forward-neutron selection from Coulomb dissociation. Independent of the dilepton production, either nucleus can absorb additional soft photons from its partner and subsequently emit neutrons during nuclear de-excitation. Forward-neutron multiplicity thus serves as an experimental selector of the impact parameter $b$, weighting tagged events toward smaller nuclear separations. At a given $b$, the mean number of photon absorptions leading to neutron emission is~\cite{Vidovic:1993Dissociation,Baltz:2009Breakup,Brandenburg:2020ozx,Zha:2021jhf}
\begin{equation}
 \mu_i(b)=\int_{\omega_{\rm th}}^\infty \dd\omega\,
 n_j(\omega,b)\,\sigma_{\gamma A_i\to Xn}(\omega),\quad j\ne i .
 \label{eq:neutronexcitation}
\end{equation}
Here, $n_j=\dd^3N_j/(\dd\omega\,\dd^2\boldsymbol b)$ is the photon flux from nucleus $j$, $\sigma_{\gamma A_i\to Xn}$ is the photonuclear cross section for neutron emission of nucleus $i$, and $\omega_{\rm th}$ is the corresponding threshold. The integration variable $\omega$, along with $n_j$, $\sigma_{\gamma A_i\to Xn}$, and $\omega_{\rm th}$, is evaluated in the rest frame of the excited nucleus $i$. Because individual photon absorptions by nucleus $i$ occur independently at a given $b$, the number of such absorptions follows a Poisson distribution with mean $\mu_i(b)$,
\begin{equation}
 \Pi_i(N|b)=e^{-\mu_i(b)}\frac{\mu_i(b)^N}{N!}.
 \label{eq:absorptionpoisson}
\end{equation}
The probabilities for zero-neutron and at-least-one-neutron emission are $P_{0n}^{(i)}=e^{-\mu_i(b)}$ and $P_{Xn}^{(i)}=1-e^{-\mu_i(b)}$, respectively. Independent excitation of the two nuclei therefore yields
\begin{align}
 P_{0n0n}(b)&=e^{-\mu_1(b)-\mu_2(b)},\nonumber\\
 P_{XnXn}(b)&=[1-e^{-\mu_1(b)}][1-e^{-\mu_2(b)}].
 \label{eq:neutronweights}
\end{align}
The two weights select zero forward neutrons from either nucleus or at least one from each, respectively. The neutron-inclusive cross section uses $P_{\rm incl}=1$.

\subsection{Soft-photon radiation and recoil}\label{sec:soft}
In the soft-photon limit, emission of a photon with momentum $k_\gamma$ and polarization $\varepsilon^\mu$ factorizes from the production amplitude~\cite{Dittmaier:1999mb}. The charges and momenta of the outgoing massive leptons determine the universal soft current $J^\mu$,
\begin{align}
 {\cal M}_{\gamma,X}&=e\varepsilon_\mu^*J^\mu{\cal M}_X
 +{\cal O}(E_\gamma^0),\\
 J^\mu&=\frac{\bar p_+^\mu}{\bar p_+\cdot k_\gamma}
 -\frac{\bar p_-^\mu}{\bar p_-\cdot k_\gamma},
 \qquad k_\gamma\cdot J=0 .
 \label{eq:soft}
\end{align}
Keeping the leading term in the soft-photon expansion, the polarization-summed squared amplitude is given by
\begin{align}
 \sum_{\lambda_\gamma}|{\cal M}_{\gamma,X}|^2\simeq
 e^2|{\cal M}_X|^2\bigg[&
 \frac{2\bar p_+\cdot\bar p_-}
 {(\bar p_+\cdot k_\gamma)(\bar p_-\cdot k_\gamma)}\nonumber\\
 &-\frac{m_\ell^2}{(\bar p_+\cdot k_\gamma)^2}
 -\frac{m_\ell^2}{(\bar p_-\cdot k_\gamma)^2}\bigg].
 \label{eq:softsquare}
\end{align}
The differential soft-photon emission probability is
\begin{equation}
 \dd\mathcal P_s=e^2(-J^2)\frac{\dd^3\boldsymbol k_\gamma}{(2\pi)^3\,2E_\gamma},
 \label{eq:softprobability}
\end{equation}
where $E_\gamma=k_\gamma^0$.

For this soft-photon emission, the photon energy and angles are defined in the center-of-mass frame of the $\ell^+\ell^-\gamma$ system with total four-momentum $Q$. In this frame, the photon carries four-momentum $(E_\gamma^*,\boldsymbol k_\gamma^*)$ and fractional energy $\delta=2E_\gamma^*/W$. Its emission direction about $\hat{\boldsymbol n}$ is specified by the polar and azimuthal angles $\theta_\gamma$ and $\phi_\gamma$, with $c=\cos\theta_\gamma$. With $\beta_W=\sqrt{1-4m_\ell^2/W^2}$ denoting the lepton speed for the underlying two-body production, the differential emission probability takes the form
\begin{equation}
 \dd\mathcal P_s=\frac{\aem}{2\pi}\frac{\dd\delta}{\delta}
 \dd c\,\frac{\dd\phi_\gamma}{2\pi}
 \frac{4\beta_W^2(1-c^2)}{(1-\beta_W^2c^2)^2}.
 \label{eq:kernel}
\end{equation}
This differential distribution exhibits the infrared divergence $\dd\mathcal P_s/\dd E_\gamma^*\propto1/E_\gamma^*$ in the soft limit. For relativistic leptons, the radiation is strongly collimated along the outgoing lepton directions, while the finite lepton mass $m_\ell$ regulates this collinear enhancement. At the upper kinematic boundary, $E_\gamma^*$ extends up to $(W^2-4m_\ell^2)/(2W)$, where photon energy loss drives the final pair down to the mass threshold $M=2m_\ell$.

Across the radiative phase space, emitting a photon with four-momentum $k_\gamma$ shifts the pre-radiation pair $(Q, W, \boldsymbol Q_T, Y)$ into the observable final state $(q, M, \boldsymbol q_T, y)$ with $q=p_++p_-=Q-k_\gamma$. The final lepton pair carries a reduced invariant mass $M=\sqrt{q^2}$, recoiling transverse momentum $\boldsymbol q_T=\boldsymbol Q_T-\boldsymbol k_{\gamma T}$ ($q_T=|\boldsymbol q_T|$), and shifted rapidity $y=\tfrac12\ln[(q^0+q^z)/(q^0-q^z)]$. In the $Q$ rest frame, this pair recoils against the photon with four-momentum $q^*=(W-E_\gamma^*,-\boldsymbol k_\gamma^*)$, fixing $M^2=W^2-2WE_\gamma^*$ and a recoil velocity $\boldsymbol\beta_q^*=-\boldsymbol k_\gamma^*/(W-E_\gamma^*)$. Within the recoiling pair rest frame, kinematic reconstruction preserves the lepton axis $\hat{\boldsymbol n}$. The reduced mass $M$ then sets the individual lepton energies and momentum magnitudes, giving $p_\pm^{(q)}=(M/2,\,\pm M\beta_M\hat{\boldsymbol n}/2)$ with $\beta_M=\sqrt{1-4m_\ell^2/M^2}$. A first boost by $\boldsymbol\beta_q^*$ takes these four-momenta from the pair rest frame back to the $\ell^+\ell^-\gamma$ center-of-mass frame, and a second boost with velocity $\boldsymbol\beta_Q=\boldsymbol Q/Q^0$ transforms the leptons to the laboratory,
\begin{equation}
 p_\pm=\Lambda(\boldsymbol\beta_Q)
 \Lambda(\boldsymbol\beta_q^*)p_\pm^{(q)}.
 \label{eq:leptonreconstruction}
\end{equation}
Here $\Lambda$ denotes a rotation-free Lorentz boost. Experimental single-track selections on transverse momentum $p_T$ and pseudorapidity $\eta$ are applied directly to these reconstructed laboratory four-momenta $p_\pm$, from which the pair momentum and angular observables are calculated. Unlike treatments that hold pre-radiation pair kinematics fixed, this post-radiation reconstruction accounts for both single-track acceptance loss from photon energy loss and radiative distortions of the observed angular distributions.

Implementing this post-radiation scheme partitions the cross section at a soft-photon threshold $E_{\min}$ into two-lepton and resolved-photon contributions,
\begin{align}
 \dd\sigma^{(2)}_{X,C}
 &=w_2(W,E_{\min})\,\dd\sigma^{\mathrm{prod}}_{X,C},\nonumber\\
 \dd\sigma^{(\gamma)}_{X,C}
 &=\dd\sigma^{\mathrm{prod}}_{X,C}\,\dd\mathcal P_s .
 \label{eq:master}
\end{align}
Here the two-lepton contribution combines virtual and unresolved-photon corrections ($E_\gamma^*<E_{\min}$) at unshifted two-body kinematics, whereas the resolved-photon contribution ($E_\gamma^*>E_{\min}$) incorporates photon recoil through the reconstructed lepton momenta. Experimental track selections are applied to the corresponding lepton momenta in each channel before the pair momentum and angular distributions are evaluated. Matching the inclusive radiative weight across $E_{\min}$ relates the two-body coefficient $w_2$ to the photon-inclusive normalization $K_\gamma(W)$ by
\begin{equation}
 w_2(W,E_{\min})=K_\gamma(W)
 -\int_{E_\gamma^*>E_{\min}}\dd\mathcal P_s .
 \label{eq:twobodyweight}
\end{equation}
The expressions for $K_\gamma(W)$ and the integrated resolved-photon contribution determining $w_2(W,E_{\min})$ are given in Appendix~\ref{app:finite}. The photon energy and angles $(\delta,c,\phi_\gamma)$ are integrated along with the lepton-pair production phase space in Eq.~\eqref{eq:master}.

\begin{figure}[tb]
 \includegraphics[width=\columnwidth]{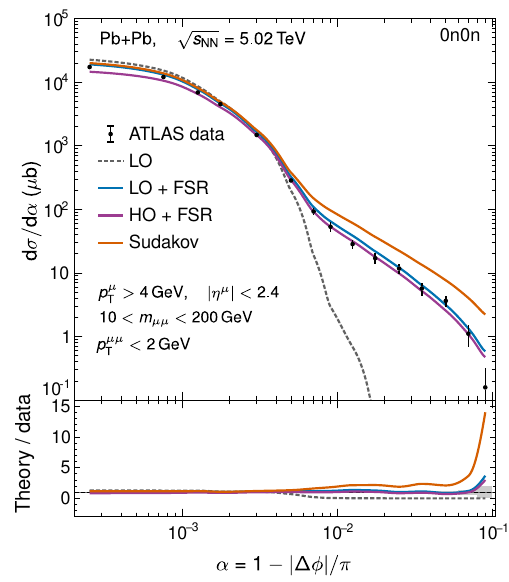}
 \caption{Muon-pair acoplanarity distribution in $0n0n$ Pb+Pb UPCs at $\sqrt{s_{\mathrm{NN}}}=5.02$ TeV with $p_T^\mu>4\GeV$, $|\eta_\mu|<2.4$, $q_T<2\GeV$ and $10<M<200\GeV$. LO+FSR and HO+FSR include photon emission through Eq.~\eqref{eq:master}. The curve labelled Sudakov represents LO+Sudakov and uses Eq.~\eqref{eq:sudakov1d}. The lower panel shows the ratio of theory to data. The points show the ATLAS measurement~\cite{ATLAS:2020epq}.}
 \label{fig:alpha}
\end{figure}

\begin{figure*}[!t]
 \includegraphics[width=\textwidth]{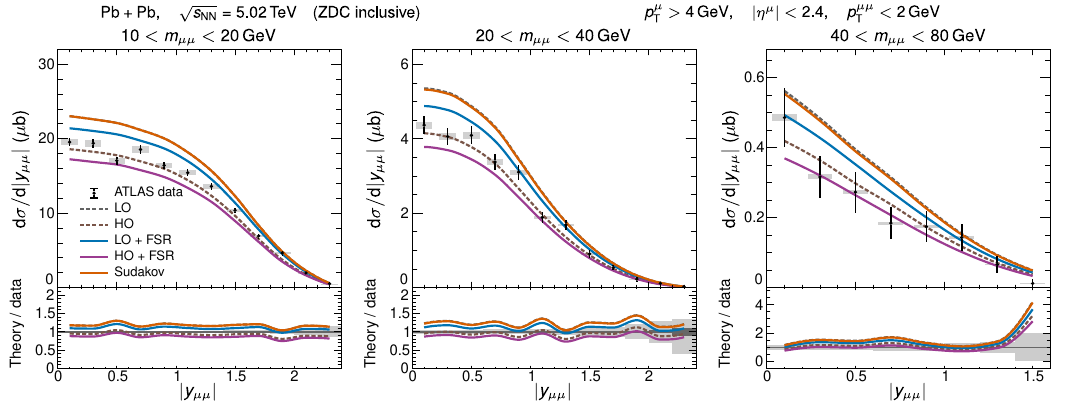}
 \caption{ZDC-inclusive muon-pair rapidity spectra in Pb+Pb UPCs at $\sqrt{s_{\mathrm{NN}}}=5.02$ TeV. The pair-mass intervals are $10$--$20$, $20$--$40$ and $40$--$80\GeV$. Both muons satisfy $p_T^\mu>4\GeV$ and $|\eta_\mu|<2.4$, and the pair satisfies $q_T<2\GeV$. The upper panels show $\dd\sigma/\dd|y|$ over the full acoplanarity range. The lower panels show the ratio of theory to data. The curve labelled Sudakov represents LO+Sudakov and uses Eq.~\eqref{eq:sudakov1d} at fixed $W$ and $Y$. The points show the ATLAS measurement~\cite{ATLAS:2020epq}.}
 \label{fig:y}
\end{figure*}

\subsection{Sudakov resummation baseline}\label{sec:sudakov}
To benchmark this four-momentum-conserving recoil treatment, we also evaluate final-state radiation via Sudakov resummation~\cite{Klein:2020jom,Shao:2022stc,Shao:2023zge}. Before photon emission, the relative transverse momentum in the pair rest frame is $\boldsymbol P_T=(\bar{\boldsymbol p}_{+T}^{(Q)}-\bar{\boldsymbol p}_{-T}^{(Q)})/2$ with $P_T=|\boldsymbol P_T|$, and the pre-radiation pair mass $W$, rapidity $Y$, and lepton direction $\hat{\boldsymbol n}$ are denoted collectively by $\Gamma=(W,Y,\hat{\boldsymbol n})$. This baseline uses the identical LO production cross section $\dd\sigma^{\mathrm{prod}}_{\mathrm{LO},C}$, obtained from $\mathcal P_{\mathrm{LO}}$ with the nuclear impact-parameter integration and neutron selection specified above, but holds the pre-radiation kinematics $(W,Y)$ fixed during photon emission. The resulting two-dimensional Fourier convolution over transverse momentum takes the form
\begin{equation}
\begin{split}
 \frac{\dd\sigma_{\mathrm{LO+Sud},C}}{\dd^2\boldsymbol q_T\,\dd\Gamma}
 ={}&\int\dd^2\boldsymbol Q_T\,
 \frac{\dd\sigma^{\mathrm{prod}}_{\mathrm{LO},C}}{\dd^2\boldsymbol Q_T\,\dd\Gamma}\\
 &\times\int\frac{\dd^2\boldsymbol r_\perp}{(2\pi)^2}
 e^{i\boldsymbol r_\perp\cdot(\boldsymbol q_T-\boldsymbol Q_T)}
 e^{-S(\boldsymbol r_\perp;\Gamma)} .
\end{split}
 \label{eq:sudakovconvolution}
\end{equation}
The vector $\boldsymbol r_\perp$ is Fourier conjugate to the pair transverse momentum.

The Sudakov exponent for this transverse-momentum convolution is
\begin{equation}
 S(r_\perp,\theta)=2\eta_S\ln\frac{Wr_\perp}{b_0}
 +K+h\ln\cos^2\theta,
 \label{eq:sudakovexponent}
\end{equation}
\begin{equation}
\begin{aligned}
 \eta_S&=\frac{\aem}{\pi}\left(2\ln\frac W{m_\ell}-1\right),\\
 h&=\frac{2\aem}{\pi}\ln\frac{2P_T}{m_\ell}.
\end{aligned}
\end{equation}
\begin{equation}
\begin{split}
 K=\frac{\aem}{\pi}\bigg\{&
 2\ln^2\frac{2P_T}{m_\ell}-2\ln^2\frac W{m_\ell}\\
 &-\ln\frac W{m_\ell}-2\ln\frac{2P_T}{m_\ell}\bigg\},
\end{split}
 \label{eq:sudakov2d}
\end{equation}
with $b_0=2e^{-\gamma_E}$ and $r_\perp=|\boldsymbol r_\perp|$. The angle $\theta$ is the azimuth of $\boldsymbol r_\perp$ relative to the positive lepton transverse momentum in the pair rest frame before photon emission.

Unlike that pair-rest-frame azimuth, the dilepton acoplanarity $\alpha = 1 - |\Delta\phi_{\ell^+\ell^-}|/\pi$ is defined in the laboratory frame from the azimuthal opening angle $\Delta\phi_{\ell^+\ell^-} \in [0,\pi]$ between the two leptons. Because $\alpha$ probes azimuthal broadening out of the back-to-back axis, the one-dimensional Sudakov kernel acts on the component of $\boldsymbol q_T$ perpendicular to the projected lepton direction in the transverse plane~\cite{Shao:2023zge}. With $r_x$ denoting the coordinate Fourier conjugate to this transverse-momentum component, the one-dimensional Sudakov exponent is
\begin{equation}
 S_\alpha(r_x)=\frac{\aem}{2\pi}\left[L_b^2-3L_b-\ell_b^2+\ell_b\right],
 \label{eq:sudakov1d}
\end{equation}
where $L_b=\ln(W^2/\mu_b^2)$ and $\ell_b=\max[0,\ln(m_\ell^2/\mu_b^2)]$, with
\begin{equation}
 \mu_b=\min\left(W,\frac{b_0}{|r_x|}\right).
\end{equation}

Together with this LO+Sudakov baseline, we compare the four calculations (LO, HO, LO+FSR, and HO+FSR) below with LHC ATLAS and RHIC STAR measurements of the acoplanarity and rapidity spectra as well as the azimuthal harmonics to disentangle multiphoton Coulomb suppression from final-state soft-photon recoil.

\begin{figure*}[!t]
 \includegraphics[width=\textwidth]{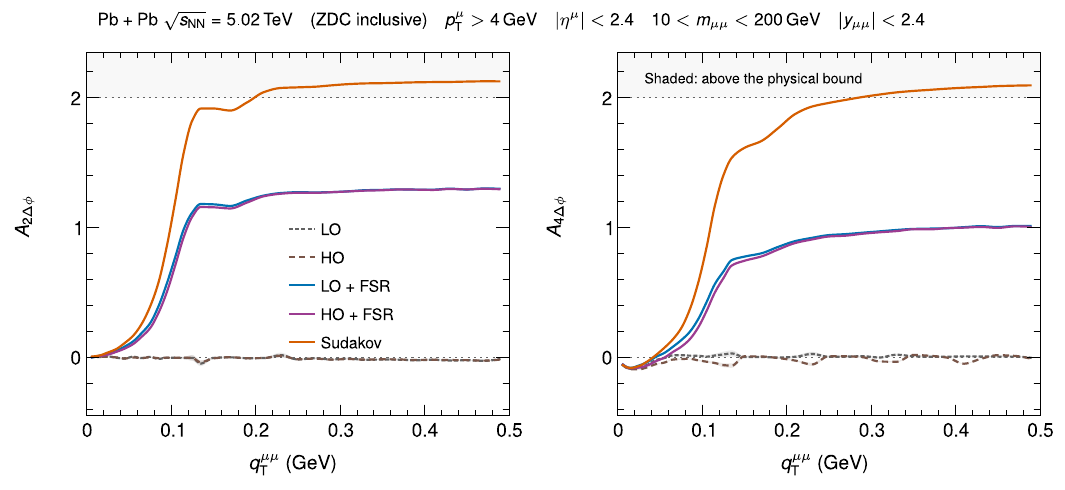}
 \caption{Amplitudes $A_2$ and $A_4$ of the azimuthal modulations in ZDC-inclusive Pb+Pb UPCs at $\sqrt{s_{\mathrm{NN}}}=5.02$ TeV. The horizontal axis $q_T^{\mu\mu}$ denotes the pair transverse momentum $q_T$. The selection is $p_T^\mu>4\GeV$, $|\eta_\mu|<2.4$, $10<M<200\GeV$ and $|y|<2.4$. The figure uses $\Delta\phi$ for the angle in Eq.~\eqref{eq:harmonicangle}. The curve labelled Sudakov represents LO+Sudakov. The shaded region marks $A_n>2$ (Appendix~\ref{app:sudakov}).}
 \label{fig:momentslhc}
\end{figure*}

\begin{figure*}[!t]
 \includegraphics[width=\textwidth]{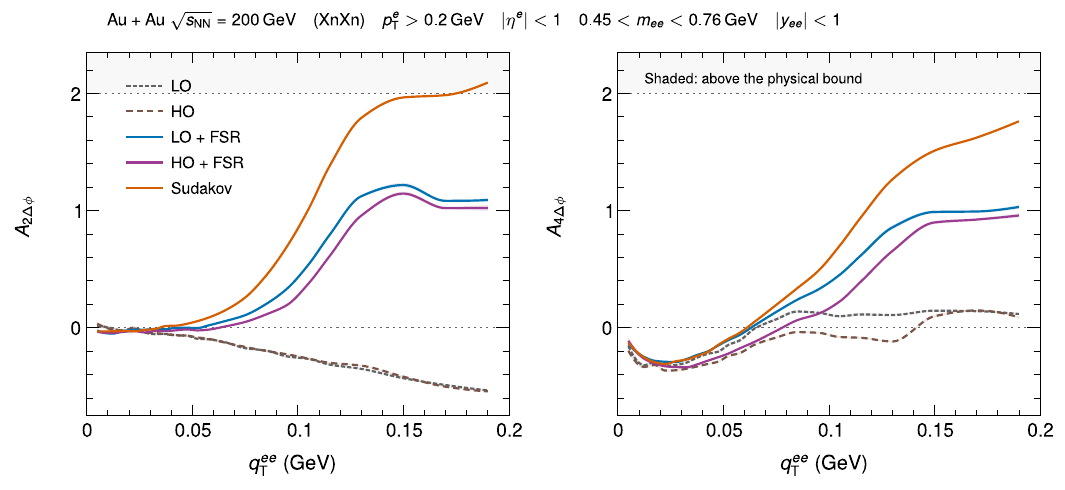}
 \caption{Amplitudes $A_2$ and $A_4$ of the azimuthal modulations in $XnXn$ Au+Au UPCs at $\sqrt{s_{\mathrm{NN}}}=200$ GeV. The horizontal axis $q_T^{ee}$ denotes the pair transverse momentum $q_T$. The selection is $p_T^e>0.2\GeV$, $|\eta_e|<1$, $0.45<M<0.76\GeV$ and $|y|<1$. The angle and amplitudes are defined in Eqs.~\eqref{eq:harmonicangle} and \eqref{eq:amplitudes}. The curve labelled Sudakov represents LO+Sudakov. The shaded region marks $A_n>2$ (Appendix~\ref{app:sudakov}).}
 \label{fig:momentsstar}
\end{figure*}

\section{Results}\label{sec:results}
To separate final-state radiative recoil from strong-field Coulomb effects, we first calculate the muon-pair acoplanarity spectrum in LHC Pb+Pb UPCs at $\sqrt{s_{\mathrm{NN}}}=5.02$ TeV (Fig.~\ref{fig:alpha}). Following the ATLAS measurement~\cite{ATLAS:2020epq}, events are selected with no forward neutron emission from either nucleus ($0n0n$). The fiducial phase space requires single-muon transverse momentum $p_T^\mu>4\GeV$ and pseudorapidity $|\eta_\mu|<2.4$, together with pair invariant mass $10<M<200\GeV$ and transverse momentum $q_T<2\GeV$ (labeled $m_{\mu\mu}$ and $p_T^{\mu\mu}$ in the figure). These exclusive criteria define a clean experimental benchmark spanning both the coherent back-to-back peak and the recoil-broadened tail.

Across this fiducial benchmark in Fig.~\ref{fig:alpha}, the tiny transverse momenta ($k_T\sim 1/R_A$) of the incoming coherent photons produce a narrow acoplanarity peak near the back-to-back configuration. As $\alpha$ increases, the nonradiative LO spectrum falls steeply, and final-state soft-photon recoil of the outgoing muons becomes the dominant contribution in the tail~\cite{Klein:2020jom,Shao:2023zge,ATLAS:2020epq}. Higher-order Coulomb exchanges mainly suppress the overall yield rather than reshaping the tail slope. Over $0.004<\alpha<0.020$, the HO+FSR cross section lies 11--19\% below LO+FSR with only a slight change in its $\alpha$ dependence. Together with this 11--19\% Coulomb suppression, the on-shell post-radiation kinematics accounting for single-muon $p_T^\mu>4\GeV$ acceptance losses reproduces the ATLAS data in the recoil-broadened tail near $\alpha\sim10^{-2}$. In contrast, the LO+Sudakov prediction neglects radiative energy loss in the fiducial selection and noticeably overestimates the measured tail cross section.

To test how these cross-section differences extend across pair rapidity and mass, Fig.~\ref{fig:y} shows the ZDC-inclusive (neutron-inclusive) dimuon rapidity spectra $d\sigma/d|y|$ in Pb+Pb UPCs at $\sqrt{s_{\mathrm{NN}}}=5.02$~TeV~\cite{ATLAS:2020epq}. Within the ATLAS fiducial selection, both final-state muons satisfy $p_T^\mu>4\GeV$ and $|\eta_\mu|<2.4$, while the pair transverse momentum is restricted to $q_T<2\GeV$. In terms of the reconstructed dimuon rapidity $|y_{\mu\mu}|\equiv |y|$ and invariant mass $m_{\mu\mu}\equiv M$, the fiducial spectra span three mass intervals: $10<M<20$, $20<M<40$, and $40<M<80\GeV$.

Across all three mass intervals, final-state radiation substantially lowers the LO+FSR and HO+FSR fiducial cross sections below their nonradiative baselines. Higher-order Coulomb corrections reduce the yields further, placing the ATLAS measurements~\cite{ATLAS:2020epq} between the LO+FSR and HO+FSR predictions in the two lower mass intervals. Unlike LO+FSR and HO+FSR, the LO+Sudakov spectra remain nearly indistinguishable from the nonradiative LO results. With the pre-radiation pair mass $W$ and rapidity $Y$ held fixed (plotted versus $|Y|$), LO+Sudakov reevaluates the muon cuts only as $q_T$ varies, omitting photon energy loss. LO+FSR and HO+FSR capture the resulting fiducial acceptance loss by reconstructing the lepton four-momenta after photon emission, as radiated energy pulls single muons below the $p_T^\mu>4\GeV$ cut.

The azimuthal harmonics describe the correlation between the pair transverse momentum and the lepton direction. Here $\phi$ (denoted $\Delta\phi$ in the figures) is the azimuth of the positive lepton in the recoiling pair rest frame, measured relative to the laboratory $\boldsymbol q_T$ axis (Appendix~\ref{app:axes}). For LHC dimuons, we calculate the second- and fourth-order harmonics up to $q_T=0.5\GeV$ under the kinematic selection of Fig.~\ref{fig:momentslhc}. For a given transverse-momentum interval $I$, the harmonic amplitudes $A_n(I)=2\langle\cos(n\phi)\rangle_I$ are defined by
\begin{equation}
 A_n(I)=\frac{2\int_{q_T\in I}\cos(n\phi)\,\dd\sigma}
 {\int_{q_T\in I}\dd\sigma},\qquad n=2,4 .
 \label{eq:amplitudes}
\end{equation}

At $q_T\gtrsim0.1\GeV$ in Fig.~\ref{fig:momentslhc}, where the nonradiative LO and HO amplitudes are close to zero, final-state photon radiation generates sizable positive $A_2$ and $A_4$. In this recoil-dominated regime, soft photons emitted nearly collinearly along either muon govern the pair recoil, $\boldsymbol q_T\simeq-\boldsymbol k_{\gamma T}$. This collinear emission aligns $\boldsymbol q_T$ with the lepton axis and produces pronounced positive even harmonics~\cite{Hatta:2021jcd,Shao:2022stc,Shao:2023zge}. In these normalized ratios, nuclear Coulomb corrections have minimal impact under the ZDC-inclusive selection, keeping HO+FSR very close to LO+FSR. Toward large $q_T$, both LO+FSR and HO+FSR approach a smooth plateau. With the QED production input and kernel used here, the two-dimensional Sudakov convolution can give $A_n>2$ in part of the displayed range (Appendix~\ref{app:sudakov}).

At $q_T\gtrsim0.1\GeV$, the same recoil mechanism governs the azimuthal asymmetries of electron--positron pairs in Au+Au collisions at $\sqrt{s_{\mathrm{NN}}}=200\GeV$ with forward neutron emission from both nuclei ($XnXn$), shown up to $q_T=0.2\GeV$ in Fig.~\ref{fig:momentsstar}. At low $q_T$, the linear polarization of the coherent photon field produces negative nonradiative modulations, whereas at $q_T\gtrsim0.1\GeV$ collinear photon recoil overtakes this initial-field anisotropy: it reverses $A_2$ from negative to positive and drives $A_4$ positive. In this recoil-dominated regime, the radiative $A_2$ and $A_4$ from LO+FSR and HO+FSR remain substantially smaller than the LO+Sudakov predictions. Applying the $p_T^e>0.2\GeV$ selection to the reconstructed post-radiation lepton four-momenta captures the acceptance loss caused by photon-energy loss. Compared with LO+Sudakov, this treatment gives an acoplanarity spectrum in better agreement with the ATLAS data and radiative harmonics closer in magnitude to the STAR preliminary results~\cite{Jindal:2025InitialStages,Tamis:2025STAROverview}. Unlike the untagged LHC dimuon case, requiring $XnXn$ breakup biases the collisions toward small impact parameters, where higher-order Coulomb corrections further suppress the radiative $A_4$.

\section{Conclusions}\label{sec:conclusions}
In summary, we have unified the universal massive soft-photon current with screened multiphoton Coulomb corrections in a multidimensional Monte Carlo calculation of two-photon lepton-pair production. For each generated pair, experimental selections are applied directly to the laboratory-frame lepton four-momenta reconstructed after radiative recoil, rather than to fixed pre-radiation kinematics. This reconstruction enforces four-momentum conservation and on-shell lepton kinematics while accounting for the fiducial acceptance loss from radiative energy loss.

The fixed-$(W,Y)$ Sudakov comparison misses this fiducial acceptance loss in mass-resolved rapidity spectra. In the acoplanarity tail ($0.004 < \alpha < 0.020$), production-stage multiphoton Coulomb exchanges lower the cross section by $11\%$--$19\%$ with only a mild effect on the $\alpha$ dependence. Combining this rate suppression with final-state photon recoil describes the ATLAS spectrum more closely than the Sudakov prediction. For electron--positron pairs at RHIC, collinear photon recoil overtakes initial-field linear polarization at $q_T \gtrsim 0.1$~GeV and reverses the sign of $A_2$ from negative to positive. Across this radiation-dominated region, the radiative $A_2$ and $A_4$ remain substantially smaller than the Sudakov predictions, with magnitudes closer to the STAR preliminary results~\cite{Jindal:2025InitialStages,Tamis:2025STAROverview}. By disentangling production-stage strong-field Coulomb suppression from final-state soft-photon recoil correlations, this calculation provides a QED baseline for upcoming precision UPC measurements and for dilepton probes of quark--gluon plasma electromagnetic effects in hadronic heavy-ion collisions.

\section*{Acknowledgement}
This work is supported in part by the National Natural Science Foundation of China (NSFC) under Grant No.~12422510 and by the National Key Research and Development Program of China under Contract No.~2022YFA1604900. W. Zha is supported by the Anhui Provincial Natural Science Foundation under Grant No.~2508085JX002, the Youth Innovation Promotion Association of the Chinese Academy of Sciences, and the Chinese Academy of Sciences (CAS) under Grant No.~YSBR-088. X. Li is supported by the NSFC under Grant No.~124B2103.

\appendix
\section{Rest-frame axes for the azimuthal asymmetries}\label{app:axes}
The angle $\phi$ is evaluated in the rest frame of the final lepton pair, whose four-momentum is $q=p_++p_-$. The positive-lepton momentum is transformed from the laboratory to this frame by the rotation-free boost $\Lambda(-\boldsymbol q/q^0)$. Before the transverse axes are rotated, the Cartesian coordinate directions are retained from the laboratory. With $\phi_q^{\mathrm{lab}}=\operatorname{atan2}(q_y,q_x)$, the axes used to measure $\phi$ are
\begin{align}
 \hat{\boldsymbol x}&=(\cos\phi_q^{\mathrm{lab}},\sin\phi_q^{\mathrm{lab}},0),\nonumber\\
 \hat{\boldsymbol y}&=(-\sin\phi_q^{\mathrm{lab}},\cos\phi_q^{\mathrm{lab}},0),\nonumber\\
 \hat{\boldsymbol z}&=(0,0,1),\qquad q_T>0 .
 \label{eq:restframeaxes}
\end{align}
Thus the transverse reference axis follows the laboratory pair transverse momentum, while the longitudinal coordinate axis retains the laboratory beam-axis orientation. This specifies the beam-axis convention used for the angular distributions~\cite{Zha:2021RestFrameAxes}.

Let $\phi_+^{(q)}$ be the azimuth of the boosted positive lepton before rotating the transverse axes. The angle entering Eq.~\eqref{eq:amplitudes} is
\begin{equation}
 \phi=\phi_+^{(q)}-\phi_q^{\mathrm{lab}}\pmod{2\pi}.
 \label{eq:harmonicangle}
\end{equation}
The figure label $\Delta\phi$ denotes this same angle. The two lepton momenta are opposite in the pair rest frame, so either charge gives the same $\cos(2\phi)$ and $\cos(4\phi)$.

\section{Radiative normalization and photon integration}\label{app:finite}
The photon integral in Eq.~\eqref{eq:master} extends over $2E_{\min}/W<\delta<\beta_W^2$, where $\delta=2E_\gamma^*/W$, $W^2=Q^2$ is the invariant mass before radiation, and $E_{\min}=2\times10^{-6}\GeV$ separates resolved photons from the two-lepton contribution. The photon energy $E_\gamma^*$ is measured in the rest frame of $Q$. The upper limit follows from $M^2=W^2(1-\delta)\ge4m_\ell^2$, with $M^2=q^2$ the final pair mass. The soft current in Eq.~\eqref{eq:soft} is used over this energy range with the recoil reconstruction in Eq.~\eqref{eq:leptonreconstruction}.

The photon-inclusive factor $K_\gamma(W)$ fixes the radiative normalization in Eq.~\eqref{eq:twobodyweight}. It is evaluated using the real-photon radiator and the soft-plus-virtual correction for vector-state decay into a lepton pair~\cite{Spiridonov:2004mp,Wang:2022jqe},
\begin{align}
 K_\gamma(W)&=1+\delta_{\mathrm{SV}}^{\mathrm{ref}}
 +\int_{2E_{\min}/W}^{\beta_W^2}\frac{\dd\delta}{\delta}\,H(1-\delta),
 \label{eq:inclusivenormalization}\\
 \delta_{\mathrm{SV}}^{\mathrm{ref}}
 &=\frac{\aem}{2\pi}\bigg[-4(L_\ell-1)\ln\frac{W}{2E_{\min}}\nonumber\\
 &\quad+3L_\ell+\frac{2\pi^2}{3}-4\bigg],
 \label{eq:sv}
\end{align}
where $\delta_{\mathrm{SV}}^{\mathrm{ref}}$ includes virtual photons and real photons below $E_{\min}$ in the reference decay calculation, and $L_\ell=\ln(W^2/m_\ell^2)$. Its finite contribution enters the pair-production calculation through this choice of inclusive normalization. The dimensionless function $H$ gives the reference real-photon spectrum after angular integration,
\begin{align}
 H(1-\delta)&=\frac{\aem}{\pi}\big[1+(1-\delta)^2\big]\nonumber\\
 &\quad\times\bigg[\ln\frac{1+\beta_M}{1-\beta_M}-\beta_M\bigg],
 \label{eq:matchingradiator}
\end{align}
with $M=W\sqrt{1-\delta}$ and $\beta_M=\sqrt{1-4m_\ell^2/M^2}$, as in the recoil reconstruction. The soft-plus-virtual expression retains the logarithmic and constant terms in the relativistic limit $m_\ell^2/W^2\ll1$; the reference real-photon spectrum retains its finite-mass dependence.

The coefficient $w_2(W,E_{\min})$ is obtained by subtracting the integrated resolved-photon contribution from $K_\gamma(W)$. Integrating Eq.~\eqref{eq:kernel} over the photon angles and energy gives
\begin{equation}
\begin{split}
 \int_{E_\gamma^*>E_{\min}}\dd\mathcal P_s
 ={}&\frac{\aem}{\pi}\bigg[
 \frac{1+\beta_W^2}{\beta_W}\ln\frac{1+\beta_W}{1-\beta_W}-2\bigg]\\
 &\times\ln\frac{W\beta_W^2}{2E_{\min}} .
\end{split}
 \label{eq:resolvedintegral}
\end{equation}
The upper photon-energy limit is $W\beta_W^2/2$. Together with Eq.~\eqref{eq:inclusivenormalization}, this integral determines $w_2(W,E_{\min})$ through Eq.~\eqref{eq:twobodyweight}. The subtraction uses the same soft current as the resolved-photon contribution, while $K_\gamma(W)$ supplies the reference inclusive normalization.

The real-photon and subtraction terms are combined before numerical integration. As $E_\gamma^*\to0$, the reconstructed momenta approach the production momenta. For an infrared-safe observable, the real-photon and subtraction terms then have the same limiting selection and observable values, cancelling the soft singularity in their difference.

Numerical uncertainties are estimated from independent Monte Carlo integrations. Correlations between the angular numerator and denominator are retained when evaluating the uncertainties of $A_2$ and $A_4$, as are correlations between predictions evaluated with the same integration points.

\section{Angular bound of the Sudakov comparison}\label{app:sudakov}
For a nonnegative angular distribution, $A_n=2\langle\cos(n\phi)\rangle$ in Eq.~\eqref{eq:amplitudes} satisfies
\begin{equation}
 |A_2|\le2,\qquad |A_4|\le2 .
 \label{eq:momentbounds}
\end{equation}
For the QED production input and two-dimensional kernel used here, the Sudakov convolution can give values beyond this bound. The displayed comparison exceeds it for both $A_2$ and $A_4$ at large $q_T$ in Fig.~\ref{fig:momentslhc} and for $A_2$ near the upper end of Fig.~\ref{fig:momentsstar}. Crossing $|A_n| = 2$ implies that the angular distribution obtained from the two-dimensional Fourier transform becomes negative at certain azimuthal angles.

This behavior can be analyzed through the angular structure of the Fourier kernel in Eq.~\eqref{eq:sudakovconvolution}. At fixed production kinematics, we isolate this intrinsic kernel anisotropy through its second harmonic $A_2^{\mathrm{kernel}}$, defined with the same factor-of-two normalization as $A_2$. The corresponding azimuthal angle is measured between the transverse recoil $\boldsymbol q_T-\boldsymbol Q_T$ and the production lepton transverse momentum $\boldsymbol P_T$. Evaluating the two-dimensional Fourier transform of the Sudakov exponent in Eq.~\eqref{eq:sudakovexponent} then yields
\begin{equation}
 A_2^{\mathrm{kernel}}=
 \frac{2h(1-\eta_S)}{\eta_S(1-h)} ,
 \label{eq:fourierpositivity}
\end{equation}
where $h$ and $\eta_S$ are the exponents defined in Sec.~\ref{sec:theory}. For $0<h<1/2$, the angular factor $|\cos\theta|^{-2h}$ is integrable. The physical parameter range considered here also has $0<\eta_S<1$.

Within these bounds, at finite lepton mass ($2P_T\le W\beta_W<W$), the $90^\circ$ transverse production configuration $2P_T=W\beta_W$ gives $\eta_S=h-(\aem/\pi)(1+2\ln\beta_W)$ directly from the definitions. Throughout the relativistic regime $\beta_W>e^{-1/2}$, which covers all LHC and RHIC kinematic regions studied here, this relation enforces $0<\eta_S<h<1/2$ and consequently $A_2^{\mathrm{kernel}}>2$. For these parameters, the kernel has negative angular contributions. The values obtained after convolution depend on the QED production input and the treatment of the radiative kernel. The harmonics shown in the figures are then obtained after convolution with the production cross section and application of the experimental selection, as specified in Eq.~\eqref{eq:amplitudes}.

\bibliography{references,restframe_axis_20261019,softcollinear_20261021}
\end{document}